\documentclass[fleqn,usenatbib]{mnras}

\usepackage{newtxtext}
\usepackage{CJK}
\usepackage{mathptmx}
\usepackage[T1]{fontenc}

\DeclareRobustCommand{\VAN}[3]{#2}
\let\VANthebibliography\thebibliography
\def\thebibliography{\DeclareRobustCommand{\VAN}[3]{##3}\VANthebibliography}

\usepackage{graphicx}	% Including figure files
\usepackage{amsmath}	% Advanced maths commands
\usepackage{rotating}
\usepackage{lmodern}

\title[Ten new co-moving binaries from Backyard worlds]{Ten new co-moving white dwarf-substellar binaries discovered as part of the Backyard Worlds Project}

\author[Casewell et al.]{
S.~L. Casewell$^{1}$ \thanks{E-mail: slc25@leicester.ac.uk},
J.~R. French$^{2}$,
B.~A. Henderson$^{1}$,
J. Debes$^{3,4}$,
P. Bergeron$^{5}$
A.~C. Schneider$^{6}$, \newauthor
A.~J.\ Burgasser$^{7}$, 
Daniella Bardalez Gagliuffi$^{8}$,
Rocio Kiman$^{9}$,
N.~P. Gentile Fusillo$^{10,11}$, S. Blouin$^{12}$,  \newauthor
M.~J. Kuchner$^{13}$,
J.~K. Faherty$^{14}$,
A.~M. Meisner$^{15,16,17}$,
J.~D. Kirkpatrick$^{18}$,
A. Rothermich$^{19,20,21}$,\newauthor
F. Marocco$^{18}$,
J. Gagn\'e $^{22,23}$, 
T. P. Bickle$^{24}$,
L. Gramaize$^{25}$, L. K. Hamlet$^{25}$, M. Kabatnik$^{25}$, F. Kiwy$^{25}$, \newauthor A. Sainio$^{25}$,  C. Tanner$^{25}$, V. Thakur$^{25}$ 
\\
$^{1}$ School of Physics and Astronomy, University of Leicester, University Road, Leicester LE1 7RH, UK\\
$^{2}$ School of Physics and Astronomy, University of Birmingham, Edgbaston, Birmingham B15 2TT, UK\\
$^{3}$The Space Telescope Science Institute, 3700 San Martin Dr., Baltimore, MD 21218, USA\\
$^{4}$Aura for ESA, USA \\
$^{5}$D\'epartement de Physique, Universit\'e de Montr\'eal, C.P. 6128, Succ. Centre-Ville,
Montr\'eal, Qu\'ebec H3C 3J7, Canada\\
$^{6}$United States Naval Observatory, Flagstaff Station, 10391, West Naval Observatory Road, Flagstaff, AZ 86005, USA\\
$^{7}$Department of Astronomy \& Astrophysics, UC San Diego, La Jolla, CA 92093, USA\\
$^{8}$Department of Physics \& Astronomy, Amherst College, 25 East Drive, Amherst, MA 01003, USA\\
$^{9}$Department of Astronomy, California Institute of Technology, Pasadena, CA91125, USA\\
$^{10}$Dipartimento di Fisica, Università di Trieste, Via Alfonso Valerio, 2, 34127 Trieste, Italy\\
$^{11}$INAF-Osservatorio Astronomico di Trieste, Via G.B. Tiepolo 11, 34143 Trieste, Italy
$^{12}$ Department of Physics and Astronomy, University of Victoria, Victoria, BC V8W 2Y2, Canada\\
$^{13}$Exoplanets and Stellar Astrophysics Laboratory, NASA Goddard Space Flight Center, 8800 Greenbelt Road, Greenbelt, MD 20771, USA\\
$^{14}$Department of Astrophysics, American Museum of Natural History, Central Park West at 79th Street, New York, NY 10024, USA\\
$^{15}$NSF National Optical-Infrared Astronomy Research Laboratory, 950 N. Cherry Avenue, Tucson, AZ 85719, USA\\
$^{16}$Center for Astrophysics—Harvard \& Smithsonian, 60 Garden Street, Cambridge, MA 02138, USA\\
$^{17}$Radcliffe Institute for Advanced Study at Harvard University, 10 Garden Street, Cambridge, MA 02138, USA\\
$^{18}$IPAC, Mail Code 100-22, Caltech, 1200 E. California Boulevard, Pasadena, CA 91125, USA\\
$^{19}$Department of Astrophysics, American Museum of Natural History, New York, NY, USA\\
$^{20}$Department of Physics, Graduate Center, City University of New York, 365 5th Ave., New York, NY 10016, USA\\
$^{21}$Department of Physics and Astronomy, Hunter College, City University of New York, 695 Park Avenue, New York, NY, 10065, USA\\
$^{22}$Plan\'etarium de Montr\'eal, Espace pour la Vie, 4801 av. Pierre-de Coubertin, Montr\'eal, Qu\'ebec, Canada\\ 
$^{23}$Trottier Institute for Research on Exoplanets, Universit\'e de Montr\'eal, D\'epartement de Physique, C.P. 6128 Succ. Centre-ville, Montr\'eal, QC H3C 3J7, Canada\\
$^{24}$School of Physical Sciences,The Open University, Milton Keynes, MK7 6AA, UK\\
$^{25}$Backyard Worlds:Planet9, USA
}

\date{Accepted XXX. Received YYY; in original form ZZZ}

\pubyear{\the\year{}}

\begin{document}
\label{firstpage}
\pagerange{\pageref{firstpage}--\pageref{lastpage}}
\maketitle

\begin{abstract}
We present 10 new white dwarfs with ultracool dwarf companions discovered by citizen scientists as part of the Backyard Worlds: Planet 9 project. The sample includes 8 L dwarf companions, tripling the number of L dwarf companions known in wide orbits around white dwarfs, which includes the third known L-type subdwarf companion. The sample also includes one T dwarf to add to the 11 previously known white dwarf+T dwarf systems. We have spectroscopically confirmed 6 of the white dwarf primaries and substellar companions using optical spectra for the white dwarfs and near-infrared spectra for the companions. A kinematic analysis using proper motions shows all candidate binaries are likely to be bound and not chance alignments. Our sample also include the widest known co-moving white dwarf-brown dwarf pair with a separation of $\sim$282,000~AU.
\end{abstract}


%%%%%%%%%%%%%%%%%%%%%%%%%%%%%%%%%%%%%%%%%%%%%%%%%%

%%%%%%%%%%%%%%%%% BODY OF PAPER %%%%%%%%%%%%%%%%%%

\section{Introduction}

Since brown dwarfs were discovered, one of the most significant impediments to fully understanding these objects has been the degeneracy between their temperature, mass, radius, and age. Most known brown dwarfs  are isolated field objects, with unknown ages (e.g. \citealt{kirkpatrick}), while the objects with known ages tend to be young, with ages of less than a few 100~Myrs. These young objects are still contracting, and have significantly lower surface gravities than older brown dwarfs, a phenomenon that affects their atmospheres and hence broadband photometry. This difference can make comparisons between the older and younger objects challenging (e.g. \citealt{allers}), and highlights the importance of identifying so-called ``benchmark'' brown dwarfs orbiting stars of a known age.

However, discovering brown dwarfs orbiting stars with well constrained ages is challenging.  There are only $\sim$50 brown dwarfs transiting main sequence stars (\citealt{jan, henderson24, carmichael21} and references therein), and many of these are highly irradiated making the brown dwarf an unsuitable benchmark. Wide separation companions to main sequence stars are much more numerous (e.g. \citealt{austin, coconuts_ms}) but such stars are notoriously difficult to determine precise ages for.

The evolved form of these binaries have greater potential. Once the primary evolves off the main sequence there are only three possible options for the brown dwarf. If it is engulfed by the envelope of the primary, it spirals inwards and either collides with the core of the star and is destroyed, or causes the ejection of the envelope and ends up in a close, post-common envelope binary with a period of a few hours (e.g. \citealt{casewell2020, casewell18, parsons17, maxted2006}). In these binaries the brown dwarf is tidally locked and is highly irradiated, making them useful comparisons for hot Jupiter exoplanets, but not benchmark brown dwarfs (e.g. \citealt{naama}).  The final scenario means the brown dwarf moves outwards, increasing its orbital separation, and resulting in a wide pair. These systems of brown dwarfs orbiting white dwarf primaries offer a promising avenue to address the mass-temperature-age degeneracy issue, however such systems have so far remained relatively scarce. There are a handful of these objects known, with separations of a few arcseconds (e.g. PHL5038: \citealt{casewell24, steele09}, GD165:\citealt{becklin88}, SDSS J222551.65+001637.7AB: \citealt{french23}).

If the binary is sufficiently wide then the components may be treated as independent, but co-eval objects (e.g. \citealt{moe17, hawkins20}). The white dwarf age, which can be determined from the cooling age and the main sequence age using evolutionary models (e.g. \citealt{mist}) and the initial stellar mass from a semi-empirical initial mass-final mass relation (e.g. \citealt{casewell09, williams09, cummings}), can be assumed to be the system age.

There are only 11 such binaries with L, T or Y type secondaries spectroscopically confirmed to date (e.g. \citealt{becklin88, steele09, dayjones, luhman_0806, deacon14, meisner}), %Table \ref{binaries}), 
with additional candidates presented in \cite{elbadry, austin, bravo}. % 2MASS J02415153+2553452   

Despite many of these systems being old, only two,  VVV J12564163-6202039AB \citep{zhang24} and Wolf 1130BC \citep{mace13} have secondaries that are determined to be metal poor. Apart from the three closest systems, which often appear unresolved in surveys (GD165: \citealt{becklin88}, PHL5038: \citealt{steele09}, SDSS J222551.65+001637.7AB: \citealt{french23}), the remaining systems have been discovered via common proper motions - a technique which requires independent proper motion and distance measurements for both components. In order for both the substellar companion and the primary white dwarf to be bright enough to be detected, infrared photometry is often used.  As a result, this method favours finding companions to cool white dwarfs which are brighter in the infrared.

Amongst known systems, WD~J080648.05+221551.65 \citep{bravo} and 2MASS J02415153+2553452 \citep{deacon14} have L dwarf secondaries, while both COCONUTS-1B \citep{coconuts} and LSPM 1459+0857B \citep{dayjones} are T4/5 dwarfs and WD0806-661B is a probable Y dwarf, and likely of planetary mass \citep{luhman14, wd0806}. All of the systems are old, with ages of at least 2~Gyr, while the relatively recent discovery of WISEU 0055+5947 \citep{meisner} is probably the oldest, based on the white dwarf's low effective temperature and age estimate (4654~K and 10~Gyr). The wide separation of the brown dwarfs and white dwarfs in these systems means that the brown dwarf is unlikely to have been affected by the evolution of the white dwarf progenitor, and also that the white dwarf evolution is unlikely to have been truncated during a common envelope phase, as the companion would have had to be initially orbiting within $\sim$5~AU. This is supported by the fact that none of the white dwarfs in these systems are of low enough mass to have formed via binary evolution (e.g., \citealt{marsh, zorotovic}).  The fact that the components of these binaries are co-moving, but have not affected each other's evolution makes them ideal benchmark systems for determining the physical properties of older brown dwarfs.

\section{Discovering white dwarf-brown dwarf binaries with the Backyard Worlds project}

The Backyard Worlds: Planet 9 citizen science project was launched in 2017 \citep{kuchner17}. Backyard Worlds asks citizen scientists to visually confirm moving objects in \textit{WISE} images by using animated ``flipbooks'' which are accessible via the Zooniverse web portal \footnote{backyardworlds.org}. Each flipbook shows a time-series blink covering a random $\sim 10' \times 10'$ patch of sky. For more detail, see \citet{meisner} for a description of the processed involved and  Figure 1 of \cite{kuchner17} for an example Backyard Worlds flipbook image. 

Although the Backyard Worlds project was designed to discover very cold and nearby brown dwarfs \citep{kuchner17}, our citizen scientists are encouraged to report any moving object not presented in the literature \citep[i.e., not in the SIMBAD database;][]{simbad}. These have included known white dwarfs with an infrared excess \citep[e.g.,][]{debes19} and co-moving substellar companions to higher mass primary stars \citep[e.g.,][]{Faherty20}, and a total of $\sim$ 3,000 new L and T dwarf candidates \citep{schneider26}.

As of April 2026, Backyard Worlds counts more than 91,176 registered users, with the number of unique participants (including those not registered) estimated to be between 188,131 and 227, 034. Among these participants are $\sim$476 advanced users who collaborate closely with one another and the science team.  Our advanced users have created a number of custom motion search tools which expand the Backyard Worlds effort significantly beyond its presence on the Zooniverse web portal (e.g., WiseView; \citealt{wiseview}, AstroToolBox; \citealt{astrotoolbox}, \textsc{smdet}; \citealt{smdet}) and often make use of catalogue querying interfaces such as SIMBAD \citep{simbad}, IRSA, Vizier \citep{vizier} and the Astro Data Lab \citep{astro_data_lab}. 

These advanced users have identified over 20 candidate brown dwarfs which appeared to have a common proper motion  companion that is a $Gaia$ white dwarf \citep{gentilefusillodr3} in the same field, including the systems in \citet{coconuts} and \citet{meisner}.  Half of these are still being followed up and confirmed, but here we present 10 of these new binary candidates, their kinematics, and for 6 pairs, spectra of both components.  We find 8 L dwarf companions in our sample,  the third L-type subdwarf and a T dwarf. 

\section{Candidate systems}

All of the ten systems presented in this paper were identified by eye using the \textsc{wisview} tool \citep{wiseview}. Therefore, it was necessary to confirm their proper motions were consistent with the white dwarf primaries, as well as the likely spectral type of the substellar companion if it were at the distance of the white dwarf.  

To determine if each  pair were associated, we used the $Gaia$ DR3 parallax and proper motions for each white dwarf. All of the substellar companions,  with the exception of  2MASSJ01360922-2556079, are too faint in the optical to appear in $Gaia$ and so we determined proper motions using other catalogues, including the UKIRT Hemisphere Survey (UHS; \citealt{uhs, uhs2}), Pan-STARRS \citep{panstarrs}, The NoirLab Source Catalog DR2 \citep{nidever} and the VISTA Magellanic Cloud survey (VHS; \citealt{vms}).  For UHS, proper motions were taken directly from the DR3 catalog \citep{uhs2}.  For Pan-STARRS and VMC, we measure proper motions ourselves using the individual detections from the either the Pan-STARRS or VMC single detection catalogues.

All of the proper motions agreed within the errors for each pair, confirming identification by eye, and suggesting these systems are indeed associated. 

\begin{figure}
    \centering
    \includegraphics[width=\columnwidth]{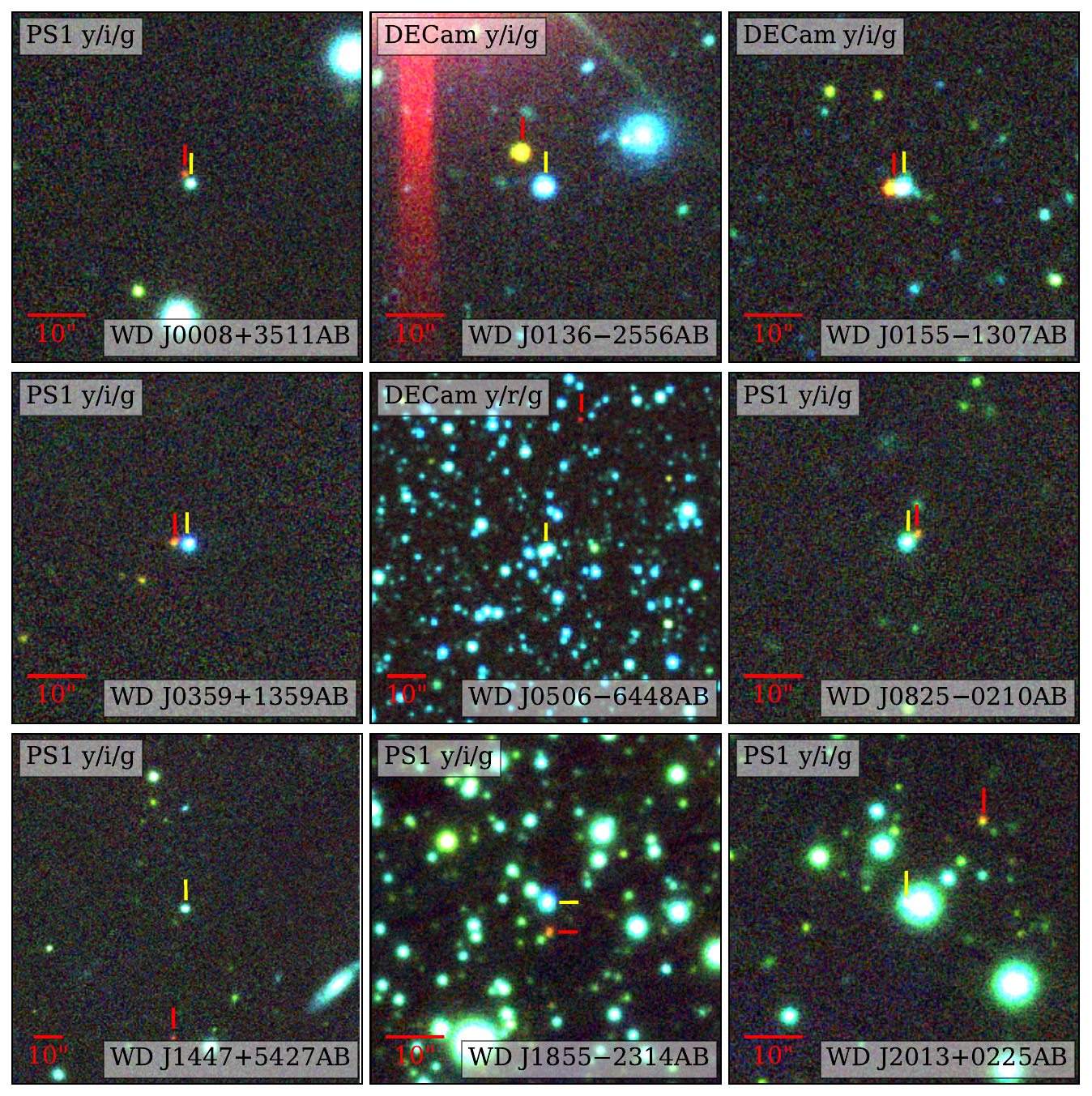}
    \caption{Multicolour images combining the $g$, $i$ and $y$ bands for targets in PanSTARRS and DECam, with the exception of J050653.57-644820.7, where there is no $i$ band image and thus an $r$ band image is used in its place. The targets are in increasing order of RA from left to right, then top to bottom.  The yellow bars indicate the positions of the white dwarfs, while red bars indicate the positions of the low-mass companions. GALEX J003930.0-491609+CWISE J003949.84-491424.0 are not included in the thumbnail picture due to its wide separation ($\sim$220").}
    \label{fig:cutouts}
\end{figure}

\begin{figure}
    \centering
    \includegraphics[width=\columnwidth]{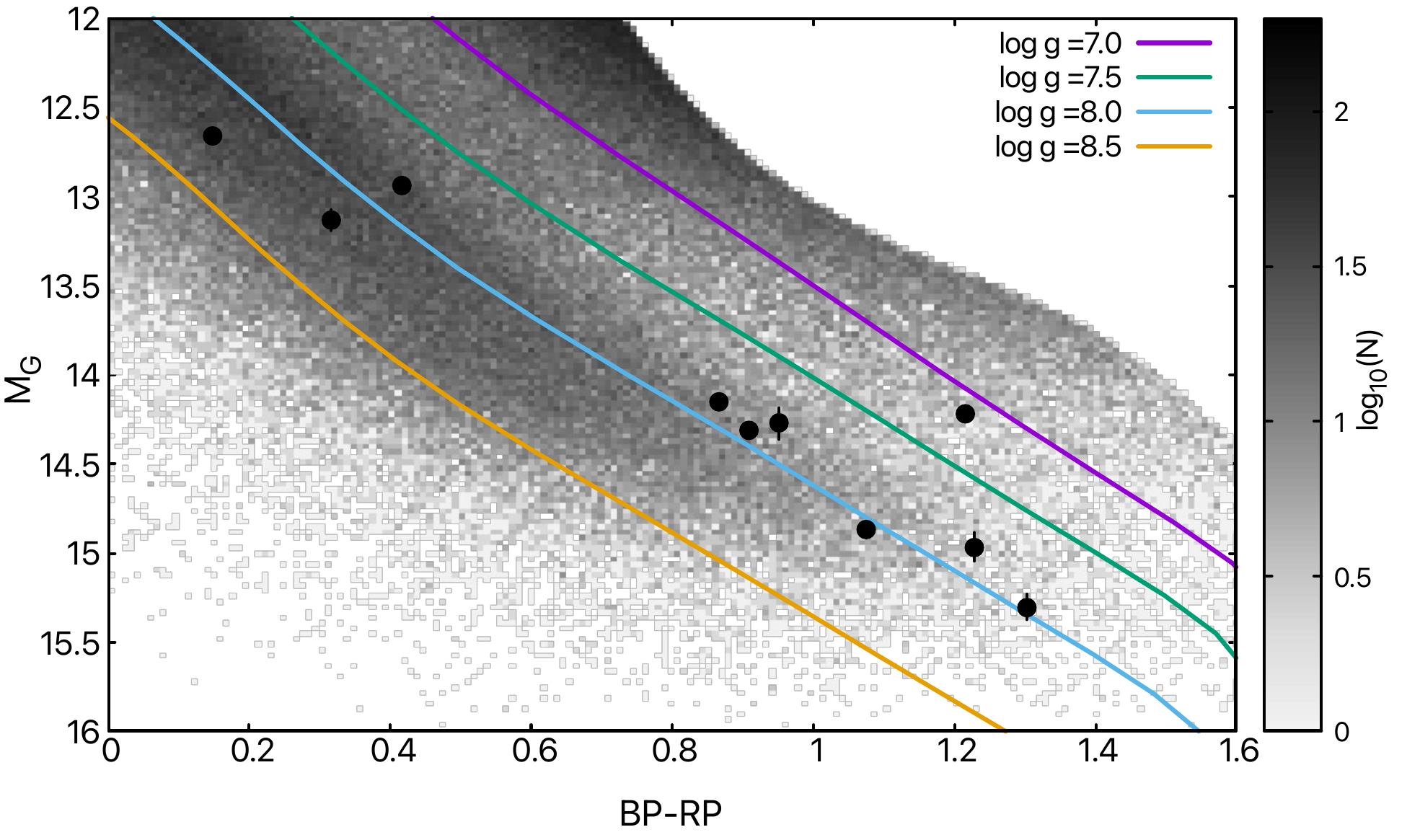}
    \caption{$Gaia$ colour-magnitude diagram showing the position of the white dwarf candidates in this paper as filled circles.  The Montreal white dwarf models are also shown as well as the 100~pc $Gaia$ DR3 sample of white dwarfs from \citet{gentilefusillodr3}.}
    \label{fig:wd_cmd}
\end{figure}

\begin{figure}
    \centering
    \includegraphics[width=\columnwidth]{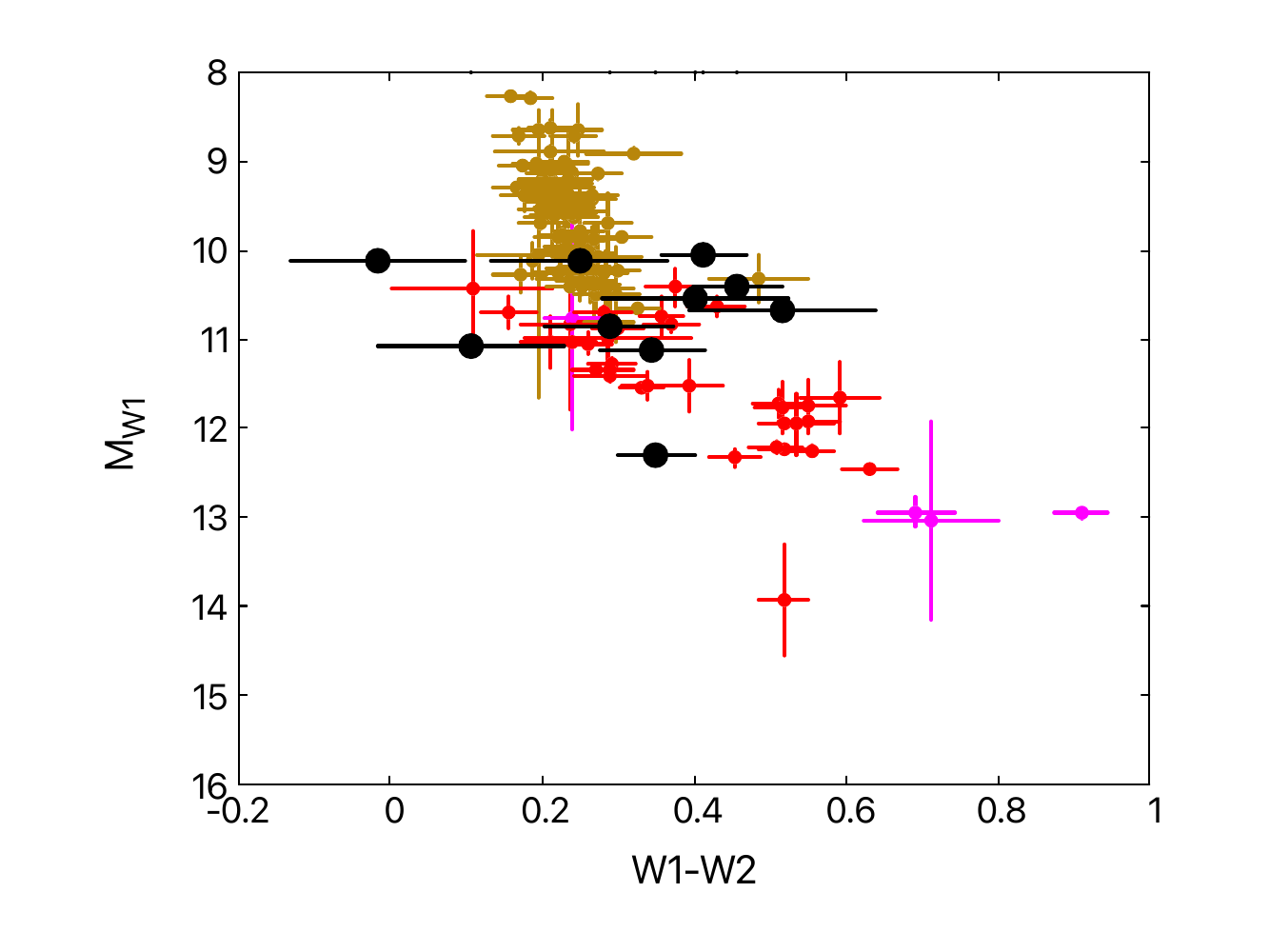}
    \caption{$WISE$ colour-magnitude diagram showing the position of the brown dwarf candidates in this paper as filled circles, assuming they are at the distance of their white dwarf companion.  The sample of objects from \citet{dupuy} are also included for reference, using their colour scheme: M6–L2 dwarfs are plotted in brown, L2.5–L9 in red and L9.5–T4 in magenta.}
    \label{fig:bd_cmd}
\end{figure}

Table \ref{table:pm} details the kinematics of the 10 candidate binary systems and Figure \ref{fig:cutouts} presents cutout images of each of the systems that were used to identify the binaries. All objects were also placed on  colour-magnitude diagrams to ensure they lay in the correct region for their assumed classification  and distance (Figures \ref{fig:wd_cmd} and \ref{fig:bd_cmd}).

\newpage

\begin{table*}
    \centering
    \caption{Kinematics and spectral types (from this work)for each candidate binary from $Gaia$ for the white dwarf and candidate brown dwarf companion. The white dwarf is the top object on each row. For ease of reference, each target will be referred to via their WD deignation and co-ordinates with the A component the white dwarf and the B component the brown dwarf.} 
    \begin{tabular}{l c c c c c c c}
       \\ \hline \\
         Name&spt&RA &dec&distnce&$\mu_\alpha$& $\mu_\delta$& source\\ 
         &&&&pc&  masyr$^{-1}$&  masyr$^{-1}$&\\
         \hline 
         
WDJ000837.22+351144.52 &DC& 2.1556694&
35.1953740&82.192$\pm$2.593& 107.975$\pm$0.424	&-73.138$\pm$0.2884 &$Gaia$ DR3%12.166514410445423
%0.39643776
\\
SDSS J000837.26+351144.2& L3&2.1559460   & 35.1958732  & & 108.98$\pm$6.23 & -80.53$\pm$6.23  & UHS DR3\\
\hline
GALEX J003930.0$-$491609 & DC&9.8759501 & -49.2693279 & 130.395$\pm$1.877&108.088 $\pm$ 0.076 & 5.748 $\pm$ 0.100 &  $Gaia$ DR3 \\
CWISE J003949.84$-$491424.0 & L4&9.9576655 & -49.2400122 & &108.8 $\pm$ 9.3 & 21.0 $\pm$ 9.4 &  NDC DR2\\ \hline
WDJ013608.94-255614.10 &DA&24.0382332&-25.9371703&72.803$\pm$0.93&
 203.037$\pm$0.184	&17.952$\pm$0.0951 &$Gaia$ DR3\\
2MASS J01360922-2556079	&L0&24.0392534  & -25.9355705 &71.507$\pm$3.13  &203.689 $\pm$ 0.644  &15.822 $\pm$0.356  & $Gaia$ DR3\\
\hline
WDJ015501.26-130749.19 & DC&28.7557229& -13.1309166 &80.250$\pm$2.852&105.930$\pm$0.435	&-131.636$\pm$0.2944&$Gaia$ DR3\\
2MASS J01550139-1307491&L2&28.7562210  & -13.1307871  && 90.84 $\pm$7.11 & -114.29$\pm$7.11  & PS1 (this work)\\
\hline
WDJ035906.38+135938.36 & DC&59.7767786 & 13.9933835 & 128.189$\pm$3.563&46.824 $\pm$ 0.227 & -136.763 $\pm$ 0.175 &  $Gaia$ DR3\\
CWISE J035906.57+135936.6 & L2&59.7773813 & 13.9935208 &  &40.9 $\pm$ 3.9 & -140.7 $\pm$ 3.9 &   PS1 (this work) \\ \hline
WDJ050653.57-644820.7&DA&76.7286130&-64.8150168& 43.574$\pm$0.182&306.582$\pm$0.130&108.814$\pm$0.124& $Gaia$ DR3\\
WISE J050653.40-644821.1&T1&76.7293639   & -64.8057848 & & 307.3$\pm$ 2.9 &  100.90$\pm$2.9  & VMC (this work)\\ 
\hline
WDJ082545.09-021024.73 & DC&126.4384505& -2.174554& 74.439$\pm$1.292&133.266$\pm$0.244	&-229.244$\pm$0.1945&$Gaia$ DR3\\
2MASS J08254496-0210230&sdL1&126.4378488 &  -2.1739868  & &128.22$\pm$1.05  &-228.21$\pm$1.05 & PS1, NSC, VHS, UHS\\
&&&&&&&(this work)\\
\hline
LSPM J1447+5427 & DC&221.7561594 & 54.4624666 &  78.376$\pm$1.245&-238.694 $\pm$ 0.209 & 26.629 $\pm$ 0.278 &   $Gaia$ DR3 \\
CWISE J144702.01+542700.9 &L4& 221.7584001 & 54.4502570 & & -232.0 $\pm$ 5.4 & 25.0 $\pm$ 5.4 &  UHS DR3 (this work)  \\ \hline
WDJ185520.08-231440.90& DA&283.8338689&
-23.2455492& 91.619$\pm$1.077&38.469$\pm$0.140	&-192.614$\pm$0.1207&$Gaia$ DR3\\
2MASS J18552007-2314461	&L0&283.8337152  & -23.2467609 & &59.77$\pm$6.35 & -189.76$\pm$6.35  & PS1 (this work)\\
\hline

WDJ201324.22+022530.42 & DA?&303.3512129 & 2.4244069 &114.312$\pm$4.458 & 68.846 $\pm$ 0.387 & -159.887 $\pm$ 0.335  &$Gaia$ DR3 \\
CWISE J201323.40+022542.0 & L1.5&303.3475170 & 2.4283457 & & 70.9 $\pm$ 2.5 & -155.5 $\pm$ 2.5 & UHS DR3 (this work)\\ \hline

  \hline
    \end{tabular}
        \label{table:pm}
\end{table*}

All the white dwarfs are detected in $Gaia$ with a high probability of being a white dwarf ($>$90 per cent) according to \citet{gentilefusillodr3} with the exception of WDJ050653.57-644820.7 which is not in the \citet{gentilefusillodr3} catalogue at all due to its location in a crowded field in front of the Large Magellanic Cloud. \citet{golovin2024} subsequently identified it as a white dwarf due to the $Gaia$ colours and measured distance to WDJ050653.57-644820.7 strongly suggesting its white dwarf status (Figure \ref{fig:wd_cmd}), 

\subsubsection*{WDJ000837.22+351144.52A}
WDJ000837.22+351144.52A (SDSS J000837.26+351144.2 was first identified as a white dwarf by \cite{jimwds} as a part of the $Gaia$ DR2 100~pc white dwarf sample. \cite{gentilefusillodr3} determined the probability of WDJ000837.22+351144.52A being a white dwarf was 0.99 and performed an SED fit on the de-reddened $Gaia$ photometry considering a hydrogen-dominated atmosphere and found that $T_{\rm eff} = 4604 \pm 288$~K and log g = $8.00 \pm 0.26$. They used a mass-radius relationship to then calculate the mass as 0.58 $\pm$ 0.15 M$_{\odot}$.  \citet{gaiaspec} determined this is a featureless DC white dwarf using the $Gaia$ spectrum.\\  
\subsubsection*{GALEX J003930.0--491609A} 
GALEX J003930.0$-$491609A (Gaia DR3 4974484895217889152) was identified as a white dwarf in $Gaia$ data by \cite{jimwds} and \cite{gentilefusillodr3}. \cite{vincent24} used the $Gaia$ XP spectrum of this source to determine it is a DC type with high likelihood, with $T_{\rm eff}$ = 9432$\pm$199 K and log g = 8.108$\pm$0.038. 

\subsubsection*{WD01360922-2556079A}
\cite{WD2} first identified WD01360922-2556079A as a white dwarf as a part of their $Gaia$ DR2 catalogue of white dwarfs. The most recent parameters from $Gaia$ DR3 are $T_{\rm eff} = 5714 \pm 100$~K with log $g = 7.93 \pm 0.07$ and a mass of 0.55 $\pm$ 0.04 $M_{\odot}$ assuming a hydogen atmosphere.  \citet{gaiaspec} detected  hydrogen features in the $Gaia$ spectrum, confirming this as a DA white dwarf.\\ 

\subsubsection*{WDJ015501.26-130749.19A}
WDJ015501.26-130749.19A was first reported as a white dwarf by \cite{WD2}. The most recent $Gaia$ DR3 SED fit with a hydrogen-dominated atmosphere gives an effective temperature of $T_{\rm eff} = 4717 \pm 343 $~K and a surface gravity of log g $= 7.9 \pm 0.3$ with a mass of  0.492 $\pm$ 0.168 M$_{\odot}$ \citep{gentilefusillodr3}. \\

\subsubsection*{WDJ035906.38+135938.36A}
WDJ035906.38+135938.36A  was identified as a white dwarf in $Gaia$ data by \cite{jimwds} and \cite{gentilefusillodr3}. \cite{vincent24} find this source to most likely have a DC type, with $T_{\rm eff}$ = 7799$\pm$266 K and log g = 7.991$\pm$0.064.  

\subsubsection*{WDJ050653.57-644820.7A}
While WDJ050653.57-644820.7A is not found in the \citep{gentilefusillodr3} catalogue due to its location close to the Galactic plane, meaning it was rejected from their candidate list. It was however noted as a new $Gaia$ white dwarf in \cite{golovin2024}.  They find $T_{\rm eff}$ = 5040$\pm$72~K if this is a DA white dwarf, with a log g of 8.04$\pm$0.05  and mass of 0.61$\pm$0.03 M$_{\odot}$.

\subsubsection*{WDJ082545.09-021024.72} WDJ082545.09-021024.72 (SDSSJ082545.09-021024.9)  was classified as a white dwarf by \citet{WD2} with a probability of 0.99. They updated their SED fit using $Gaia$ DR3 to $T_{\rm eff} = 5526 \pm 162$~K with log g $= 7.94 \pm 0.13$ \citep{gentilefusillodr3}.  \citet{gaiaspec} subsequently determined a spectral type of DC using the $Gaia$ spectra. \\

\subsubsection*{LSPM J1447+5427}
LSPM J1447+5427 was discovered as a high proper motion object in \cite{lepine2005} and was subsequently found to be a DC white dwarf in \cite{kilic2010}.  \cite{vincent24} also determine a DC type for this object, with $T_{\rm eff}$  = 4780$\pm$69 K and log(g) = 7.241$\pm$0.050. 
We also note that LSPM J1447+5427 has a $Gaia$ DR3 RUWE value of 1.436, possibly indicating a third component in this system which is supported   by the very low mass estimate from \citet{vincent24} of 0.233$\pm$0.022~M$_{\odot}$. Such a low mass could suggest a phase of
common envelope had occurred (e.g. \citealt{marsh, zorotovic}).

\subsubsection*{WDJ18552007-2314461A} WDJ18552007-2314461A was first categorised as a white dwarf by \cite{jimwds} via astrometric and photometric data from $Gaia$ DR2. Its fundamental parameters were derived by \cite{WD2} fitting the de-reddened $Gaia$ magnitudes considering a hydrogen-dominated atmosphere, giving $T_{\rm eff}$ = $7825 \pm 258$~K and log g = $7.92 \pm 0.11$. They used a mass-radius relation to calculate a white dwarf mass of 0.549 $\pm$ 0.062 M$_{\odot}$.  \citet{gaiaspec} confirmed this is a DA white dwarf, detecting hydrogen lines in the $Gaia$ spectrum. \citet{mwd} gives T$_{\text{eff}}$ = $7673 $~K and log g = $7.93$ and a mass of $0.555$ M$_{\odot}$. \\

\subsubsection*{WDJ201324.22+022530.42}
WDJ201324.22+022530.42 (Gaia DR3 4243714287321516416) is listed as white dwarf in \cite{gentilefusillodr3}, with T$_{\rm eff}$  = 5075$\pm$632 K and log g = 7.607$\pm$0.560 if DA and T$_{\rm eff}$ = 5068$\pm$524 K and log g  = 7.628$\pm$0.457 if DB. There is no $Gaia$ spectrum for this object.  For the rest of this paper we have used the DA parameters, which are within the errors of the DB paramerters. The parameters fit equally well to both a DA and DB model in  \cite{gentilefusillodr3} and so a spectrum is required to conclusively determine which it is. 

\section{Observations}
In order to refine the parameters for the white dwarfs, we obtained optical spectra of 6 of the white dwarf candidates to confirm if the atmospheres contained hydrogen (DA), helium (DB), or were featureless (DC).  We also obtained near-infrared spectra of six of the brown dwarf candidates to determine their spectral type.

 \subsection{Gemini GMOS observations of white dwarf candidates}
 We observed 6 white dwarfs of our sample with the Gemini Multi-Object Spectrograph (GMOS: \citealt{hook}) on both Gemini North and South as part of programmes GN-2022A-323, GS-2021B-Q-326, GN-2021B-Q-317, GS-2021A-320, GN-2021A-Q-316 (PI: Debes), and additional follow up is ongoing for the remaining targets. All of the white dwarfs are cool, and so we used the R400 (0.556-0.972 $\mu$m) grating with the 1\arcsec\ slit and 2$\times$2 binning centred on 0.764 $\mu$m to search for the presence of hydrogen or helium to allow us to determine the atmospheric composition. The observation details can be found in Table \ref{table:obs}. The spectra were reduced using the \textsc{dragons} reduction software designed for use with Gemini instrumentation \citep{dragons}. The software performs the bias, flat-field, bad pixel and wavelength corrections as well as the response function determined from a standard star observation.

\begin{table*}
    \centering
    \caption{Details of the observations of each target, listing the date, instrument, exposure time, airmass and number of exposures. } 
    \begin{tabular}{l c c c c c}
       \\ \hline \\
         Object &Date &Instrument&Airmass& Exposure & Number of \\
         &&&&Time (s) &exposures\\
         \hline 
         WDJ000837.22+351144.52 & 2021-11-26& GMOS-N&1.04&600&2\\
         WDJ013608.94-255614.10 & 2021-12-10& GMOS-S&1.57&300&2\\
         WDJ015501.26-130749.19 & 2021-07-02& GMOS-S&1.15&300&3\\
                                  &2021-10-16&GMOS-S&1.15&300&6\\
         WDJ050653.57-644820.7 & 2021-10-24&GMOS-S&1.27&300&4\\
         WDJ082545.09-021024.72 & 2022-01-22&GMOS-N& 1.17&550&2\\
         WDJ185520.08-231440.90 & 2021-06-09& GMOS-N&1.57&300&4\\
\hline
WDJ000837.22+351144.52B & 2023-07-26&SpeX &1.17 &195 &12 \\
         WDJ013608.94-255614.10B & 2023-07-26&SpeX&1.69 & 195&12 \\
         WDJ015501.26-130749.19B & 2023-07-26&SpeX&1.21 & 195&12 \\
         WDJ050653.57-644820.7B & 2019-12-12 &FIRE&1.322 &120 &6\\
         WDJ082545.09-021024.72B & 2021-12-17&SpeX&1.36 & 195 &8 \\
         WDJ082545.09-021024.72B & 2019-10-28 & NIRES&1.11&300&4\\
         WDJ185520.08-231440.90B & 2021-10-12&SpeX&1.59& 195 &12 \\
         
         \hline
    \end{tabular}
        \label{table:obs}
\end{table*}
 
 \subsection{Observations of brown dwarf candidates}

We used NASA's Infrared Telescope Facility (IRTF) with prism mode on SpeX, a 0.7--5.5 $\mu$m spectrograph \citep{rayner03} for six target companions. The data were observed on two sets of two half nights, on the 12th October and 17th December 2021 (UTC) as part of programme 2021B004 (PI:Casewell), and the 8th and 26th July 2023 (UTC) as part of programme 2023A030 (PI: French). The full target list could not be observed due to weather losses. Observations were taken using the 0.8$\times$15\arcsec\ slit and using the AB nodding mode and the seeing varied between 0\farcs54 and 2\farcs70 during observations. A summary of the observations can be found in Table \ref{table:obs}.

These SpeX spectra were reduced using \textsc{spextool} 4.1 \citep{cushing2004} and all individual science frames for a single object were combined during reduction. We used an A0V standard star observed  at a similar airmass to the target  in order to perform the telluric correction using the \textsc{xtellcor} package \citep{vacca2003}.

We also obtained a spectrum of WDJ082545.09-021024.72B with the Near-Infrared Echellette Spectrometer (NIRES; \citealt{wilson2004}) mounted on Keck II 10~m telescope as part of programme U187 (PI:Burgasser ) on 28 Oct 2019.  NIRES is a cross-dispersed spectrograph that provides R$\sim$2700 spectra over 0.9–2.45 microns, We obtained four 300~s images in seeing of 1\farcs05. We also observed an A0 V star  at a similar airmass and dome lamp exposures at
the start of the night for pixel response calibration. The data were
reduced using a modified version of the \textsc{Spextool} package \citep{cushing2004}
and following the procedure of \citet{vacca2003} flux calibration and telluric correction.

We used the 6.5 m Baade Magellan telescope and the
Folded-port InfraRed Echellette (FIRE; \citealt{simcoe13})
spectrograph to obtain NIR spectra of WDJ050653.57-644820.7B on 12 December 2019.  We observed using a standard ABBA nod pattern
with an exposure time of 120~s per nod, obtaining 6 exposures. We also observed an A0
standard star for telluric corrections and
obtained a NeAr lamp spectrum for wavelength calibration.
At the start of the night we also used quartz lamps as dome flats in
order to calibrate pixel-to-pixel response. The spectra were reduced
using the \textsc{firehose} package, which is based on the \textsc{mase}
and Spextool reduction packages \citep{vacca2003, cushing2004, bochanski09}.  

\section{Results}
\subsection{White dwarfs}

\begin{figure}
    \centering
   \includegraphics[trim={2.2cm 0cm 0cm 0cm}, clip, width=\columnwidth]{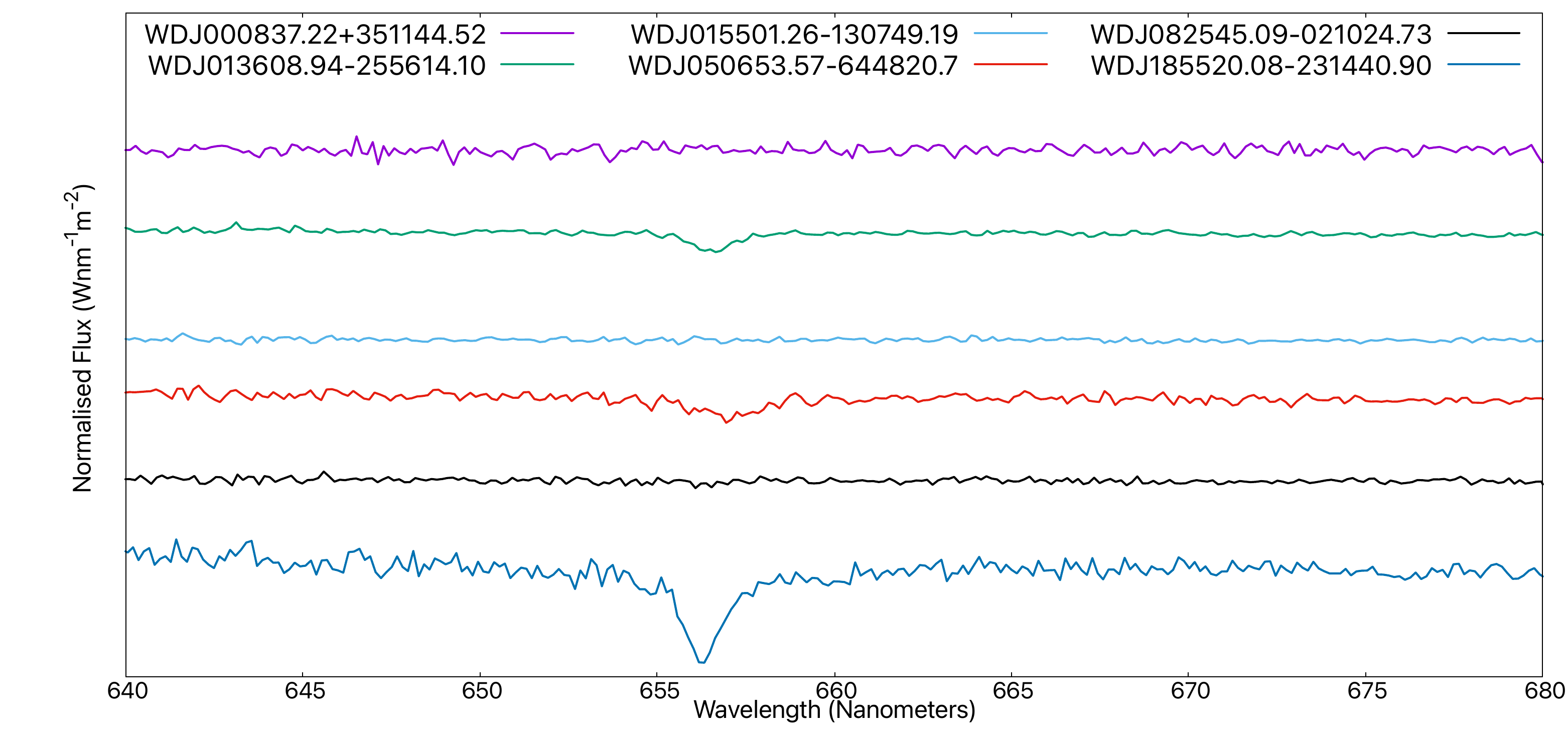}

    \caption{Zoom around the H$\alpha$ line for each of the white dwarfs observed by GMOS. H$\alpha$ was detected for WDJ013609.38-255608.8, WDJ050653.57-644820.7, and WDJ185520.12-231447.3.}
    \label{fig:halpha}
\end{figure}

\begin{table*}
 \label{table:wds}\caption{White dwarf parameters from our analysis. The four final objects use literature values for their effective temperatures and gravities. }
    \begin{tabular}{l c c c c c c}
        \hline
      Name&class& $T_{\rm eff}$&log g &Mass&  cooling age& total age\\
      &&(K)&(dex)&($M_{\odot})$&(Gyr)&(Gyr)\\
        \hline
     
WDJ000837.22+351144.52&DC&4673$\pm50$&8.071$\pm$0.042&0.622$\pm$0.04&8.31$_{-0.54}^{+0.42}$&10.63$^{+2.36}_{-1.71}$\\
 &DA&&&&8.22$_{-0.46}^{+0.42}$&10.82$^{+2.22}_{-1.03}$\\
 WD01360922-2556079 & DA&5650$\pm$90&7.890$\pm$0.032&0.552$\pm$0.027&2.32$_{-0.15}^{+0.16}$& - \\
 WDJ015501.26-130749.19 &DC&4799$\pm$42&7.905$\pm$0.047&0.522$\pm$0.039&5.75$^{+0.52}_{-0.55}$&7.02$^{+4.08}_{-1.86}$\\
 &DA&&&&4.70$^{+0.82}_{-0.57}$&-\\

WDJ050653.57-644820.7&DA&5773$\pm87$&8.238$\pm$0.024&0.737$\pm$0.023&4.67$^{+0.33}_{-0.31}$&5.29$^{+0.36}_{-0.32}$\\
WDJ082545.09-021024.72&DC&6152$\pm$80&8.241$\pm$0.027&0.741$\pm$0.020&3.86$^{+0.286}_{-0.266}$& 4.49$^{+0.84}_{-0.55}$\\
&DA&&&&3.81$^{+0.27}_{-0.27}$&4.41$^{+0.28}_{-0.26}$\\
WDJ18552007-2314461&DA&7035$\pm$30&7.796$\pm$0.016&0.478$\pm$0.012&1.182$^{+0.026}_{-0.025}$&-\\
        \hline
 GALEX J003930.0-491609&DC&9432$\pm$199&8.108$\pm$0.038&0.645$\pm$	0.034&0.88$^{+0.07}_{-0.06}$ &2.85$^{+3.11}_{-0.80}$ \\  
 &DA&&&&0.84$^{+0.07}_{-0.06}$&2.29$^{+1.74}_{-0.53}$\\
 WDJ035906.38+135938.36 &  DC&7799$\pm$266 &7.991$\pm$0.064 &0.570$\pm$0.056 & 1.28$^{+0.15}_{-0.13}$ &7.08$^{+4.84}_{-3.33}$  \\
 &DA&&&&1.21$^{+0.15}_{-0.13}$&6.14$^{+5.07}_{-2.91}$\\
 LSPM J1447+5427&DC&4780$\pm$69&7.241$\pm$0.050&0.233$\pm$0.022&2.11$^{+0.15}_{-0.17}$&-\\
 &DA&&&&1.93$^{+0.14}_{-0.09}$&-\\
 WDJ201324.22+022530.42&DA?&5075$\pm$632&7.607$\pm$0.560&0.392$\pm$0.262&2.89$^{+4.17}_{-1.26}$ &-\\
 \hline
    \end{tabular}
\end{table*}

Figure \ref{fig:halpha} shows the region around H$\alpha$ for each spectroscopically confirmed white dwarf. These spectra were used to determine the atmospheric composition for each white dwarf. H$\alpha$ was detected for WDJ013609.38-255608.8, WDJ050653.57-644820.7, and WDJ185520.12-231447.3 suggesting hydrogen rich DA white dwarfs. The remaining spectra showed no hydrogen or helium absorption features suggesting a classification of DC.

As the Gemini spectra did not cover all of the Balmer sequence for the DA white dwarfs, and some of the  white dwarfs have featureless spectra,  we performed an SED fit using the $ugriz$ Pan-STARRS photometry and the $Gaia$ distance.  The exception was WDJ050653.57-644820.7 which is not in Pan-STARRS, but does have DECam photometry, and so that was used instead, although the crowded field meant some magnitudes were contaminated by background objects (Figure \ref{fig:cutouts}, bottom left image), biasing the fit. For this object we also used the H$\alpha$ line to aid with the fitting and so the results for this object should be taken with some caution, although they do broadly agree with that in \citep{golovin2024}.

To estimate progenitor masses and total ages used the effective temperature and gravity (from our spectra or literature values) combined with thick-H layer cooling tracks for DA white dwarfs \citep{bedard20} and an initial mass-final mass relation from \citet{cummings}, MIST isochrones \citep{mist} and \textsc{wdwarfdate} \citep{wdwarfdate} for the DA white dwarfs. For the featureless white dwarfs we used both the DA and  non-DA setting in \textsc{wdwarfdate}. \textsc{wdwarfdate} uses thick H-layer cooling tracks for the DA setting and thin H-layer cooling tracks for the non-DA setting, both from \citep{bedard20}. The  results for both are consistent within the errors with the exception of 2MASS J01550139-1307491 which has too low a mass to be fit with the DA IFMR from \citep{cummings}. Some  white dwarfs have too low a log g (below the limit of 7.9 imposed in \textsc{wdwarfdate}) for use with \textsc{wdwarfdate}, and so only a cooling age can be determined due to limitations of the initial mass-final mass relation. In these cases the age should therefore be taken as a lower limit.

\subsection{Substellar companions}

\begin{figure}
    \centering
    \includegraphics[width=\columnwidth]{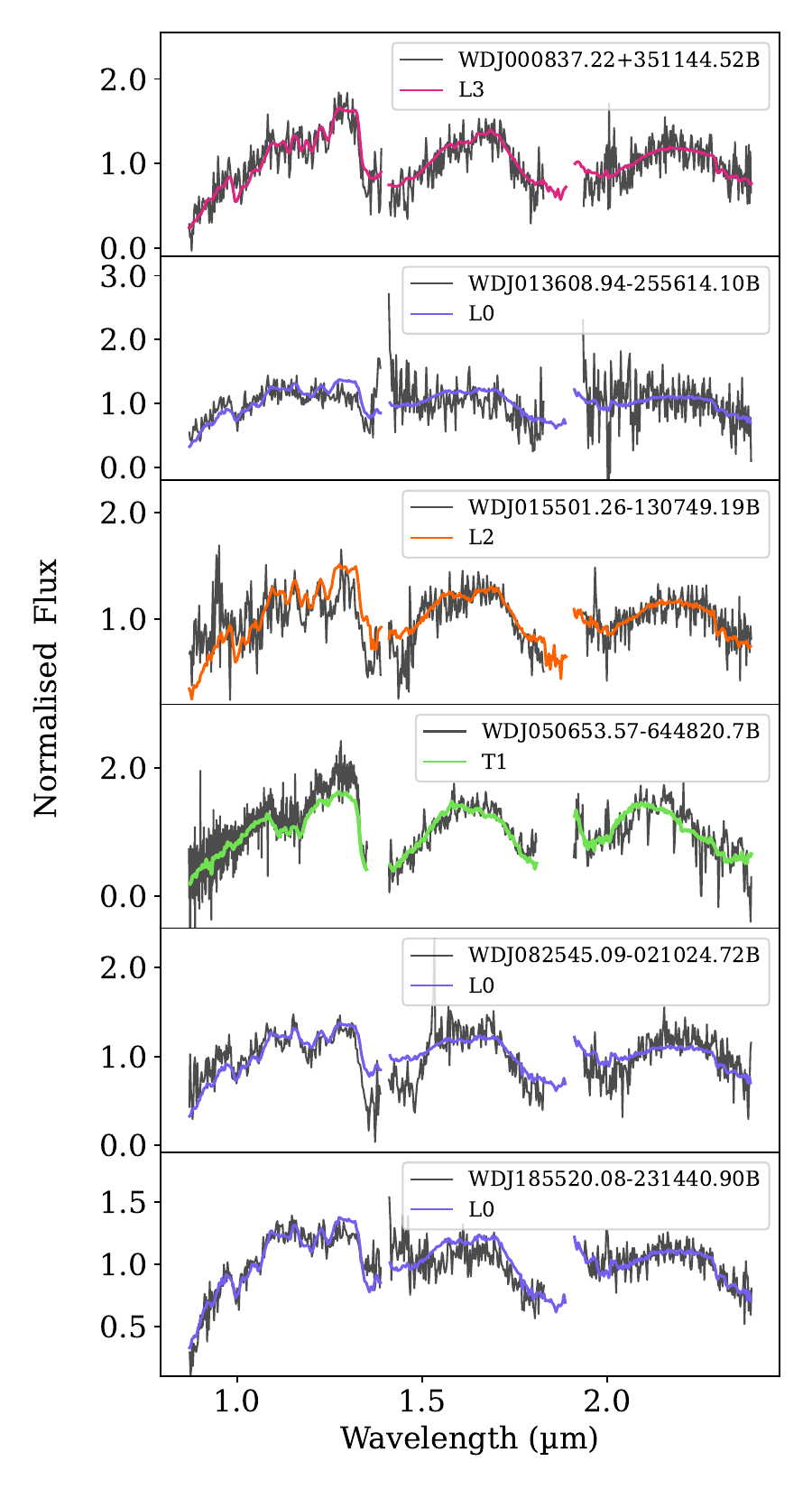}
    \caption{Low resolution spectrum of each substellar object and its best fitting model as determined from \textsc{utk}. All spectra are from SpeX on IRTF apart from for  WDJ050653.57-644820.7B which is from FIRE on Magellan.}
    \label{fig:BD_spectra}
\end{figure}

We determined the spectral type of each substellar object we observed  using the Ultracool Typing Kit (\textsc{utk}: \citealt{utk}) which is a  package designed to classify the spectral type of brown dwarfs  following the method of \citep{cruz2017}. We normalised each spectrum to 1 in each band, and then compared the spectrum for each object with template L-type brown dwarf spectra in the $J$, $H$ and $K$ bands individually (0.87--1.39~microns, 1.41--1.89~microns and 1.91--2.39~microns respectively).  This band-by-band classification is found to more accurately concur with optical-based spectral typing systems compared to other near-infrared classifications schemes for L-dwarfs (e.g. \citealt{cruz2017}). The results of the fitting can be seen in Figure \ref{fig:BD_spectra} and in Table \ref{table:pm}. The L-type spectral standards are 2MASS~J0345316+2540233, 2MASS~J04082905-1450334, 2MASS~J15065441+1321060 from \citet{cruz2017}, and the T1 spectral standard (SDSS~J01514155+1244300) is taken from the T-dwarf spectral standards listed in the SpeX PRISM library \citep{spexlib} and \cite{burgasser2006}. 

\begin{figure*}
    \centering
    \includegraphics[width=2\columnwidth]{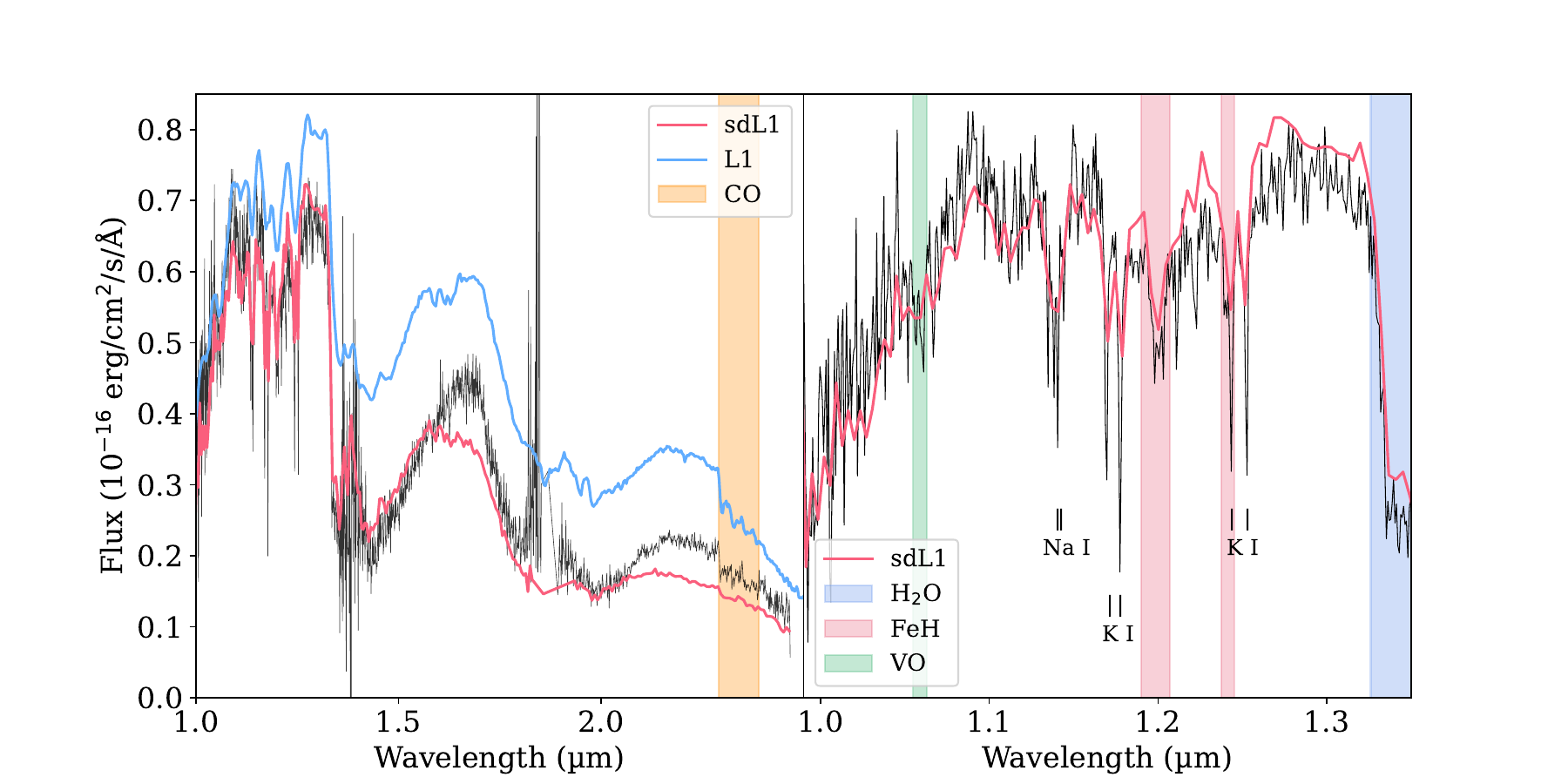}
    \caption{NIRES spectrum of WDJ082545.09-021024.72B showing absorption features. The left panel shows the entire spectrum, with the CO absorption band highlighted in yellow, and the characteristic triangular $H$-band seen in both low gravity and low metallicity brown dwarfs. An L1 brown dwarf spectrum (2MASSW J2130446-084520; \citealt{L1std}) is overplotted in light blue with an sdL1 subdwarf (CWISE J124909.08+362116.0; \citealt{sdL1std} overplotted in red. The right panel shows a zoomed version of the $J$-band spectrum. The water feature is highlighted in blue, FeH absorption bands are highlighted in red, and the VO absorption band is highlighted in green. The position of absorption lines from the Na I and K I doublets are also indicated. The NIRES spectrum has been normalised to the photometry in the $J$ band, and binned to a resolution of $\sim7$~\AA ~for clarity.}
    \label{fig:J082545niresall}
\end{figure*}

For WDJ082545.09-021024.72B, the best fitting \textsc{utk} template to the SpeX spectrum was a L0 dwarf, although the fit is not particularly good in the $H$ band. The NIRES spectrum of this object is  of much higher resolution and allowed a more detailed analysis. The spectrum shows numerous atomic and molecular absorption features (Figure \ref{fig:J082545niresall}) and a characteristic triangular \textit{H}-band seen in populations of brown dwarfs with low surface gravity or that are metal poor subdwarfs. We therefore used the higher resolution NIRES spectrum of WDJ082545.09-021024.9 to compute the the gravity sensitive indices derived by \cite{allers}:  \textit{H-cont}, KI$_{J}$, FeH$_{J}$, FeH$_{z}$ and VO$_{z}$ to determine whether a low gravity object was a better fit to the spectrum as the metal lines are sensitive to metallicity and gravity. A score of 0 is assigned if the indices are consistent with a field dwarf, a score of 1 is assigned if the indices are 1$\sigma$ away from field dwarf indices, indicating intermediate gravity, and a score of 2 is assigned if the indices strongly indicate low gravity. A final gravity score is determined by taking the median of the individual scores. The calculated values for each gravity-sensitive index are listed in Table \ref{table:grav} along with the continuum and line wavelengths or each index taken from Table 4 of \cite{allers}. 

\begin{table}
    \centering
    \caption{The gravity sensitive indices for WDJ082545.09-021024.72B derived using the methods in \citet{allers} The score is evaluated for an L0 spectral type as determined using the IRTF spectrum.}

    \label{table:grav}
    \begin{tabular}{c c c c c c}
        \hline
        Parameter & $\lambda_{line}$ & $\lambda_{1}$ & $\lambda_{2}$ & Value & Score\\
        &(\textmu m)&(\textmu m)&(\textmu m)&&\\
        \hline
        \textit{H-cont} &1.560 &1.470 &1.670 &0.99412 $\pm$	0.0009 &2\\
        KI$_{J}$ &1.244 &1.220 &1.270 &1.0169 $\pm$	0.0013 &2\\
        FeH$_{J}$ &1.200 &1.192 &1.208 &1.0208 $\pm$ 0.0028 &2\\
        FeH$_{z}$ &0.998 &0.980 &1.022 &1.0185 $\pm$ 0.0116 &2\\
        VO$_{z}$ &1.058 &1.035 &1.087 &1.0117 $\pm$ 0.0002 &0\\
        \hline
    \end{tabular}
\end{table}

These gravity-sensitive indices yield a final gravity score of 2 when compared to an L0 dwarf standard, indicating very low gravity (\textsc{vl-g}), with the exception of the VO$_z$ which is consistent with field gravity. This feature  is often weaker in subdwarfs than in field objects \citep{Zhang18} whereas for low gravity objects this feature is stronger \citep{allers}. The same  phenomenon is seen for the Na \textsc{i} and K\textsc{i} absorption lines which are weaker in low gravity objects but stronger for metal poor objects.

\begin{figure}
    \centering
    \includegraphics[width=\columnwidth]{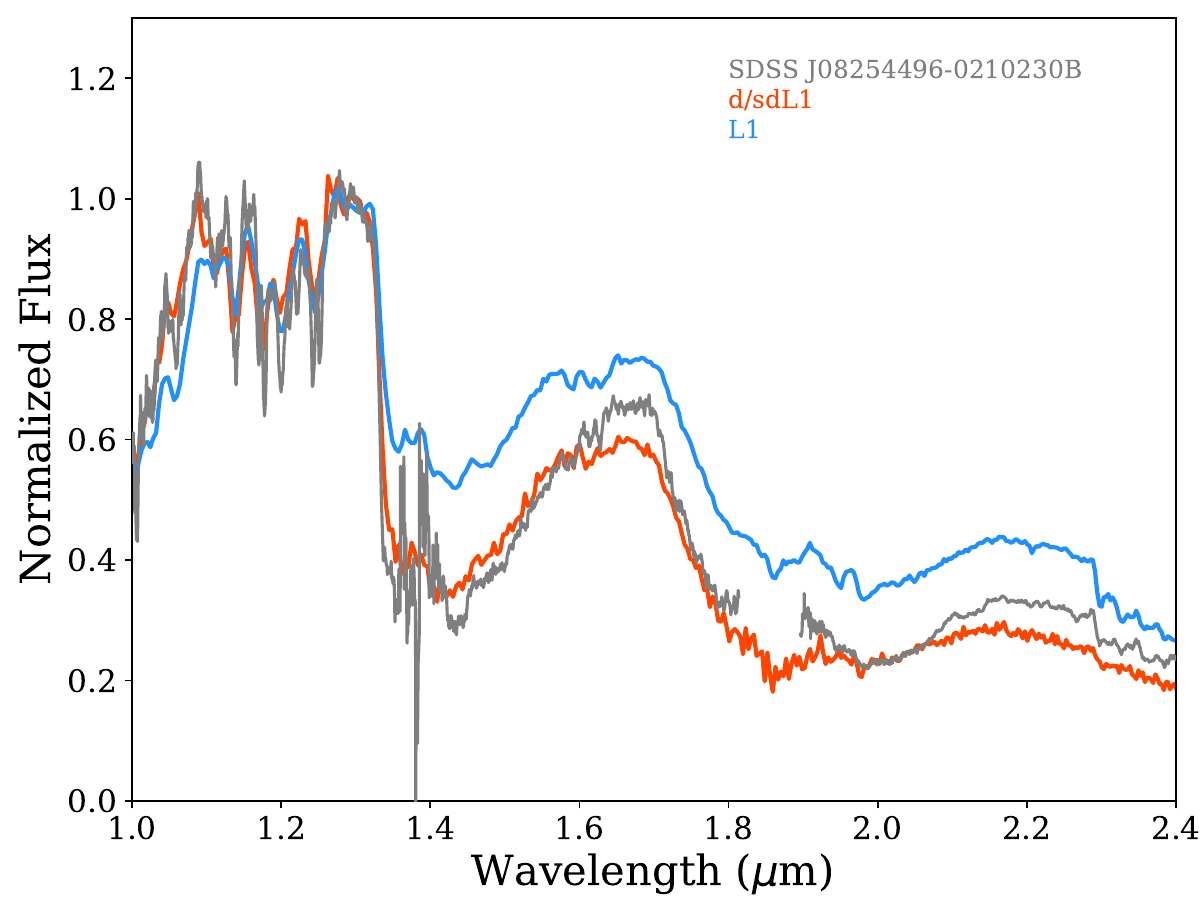}
    \caption{Fit to the SPeX spectrum of SDSS J082545.09-021024.72B comparing an L1 (blue) and sdL1 (red) template.}
    \label{sd}
\end{figure}

We then re-fit both the low resolution SpeX and high resolution NIRES spectra with subdwarf templates, obtaining a best fit spectral type of sdL1. Figure \ref{sd} shows the comparison between the field dwarf and the subdwarf template, with the subdwarf better replicating the shape of the $H$ band and the depth of the metal lines than both the L1 and L0 template in Figure \ref{fig:BD_spectra}. 

We also recalculated the gravity sensitive indices for an L1 spectral type after determining that sdL1 was the best fitting template, and still obtain a final gravity score of 2, with the exception of VO$_z$ which is still consistent with a field dwarf. 

\subsection{Photometric estimation of spectral types}

Four of our candidate systems do not have spectra of the brown dwarfs and so we determined a spectral type estimate following the method in \citep{schneider26}, using optical and infrared photometry from  Gaia DR3 \citep{gaia_phot},  the Dark Energy Survey (DES; \citealt{Abbott18, Abbott21}), Pan-STARRS \citep{panstarrs}, the NOIRLab
Source Catalog \citep{nidever}, 2 Micron All Sky-Survey  \citep{2mass}, UKIDSS \citep{ukidss}, UHS \citep{uhs2}, VHS \citep{vms} and CatWISE 2020 \citep{marocco} comparing available colour combinations to the colours of known objects using a k-Nearest neighbours machine learning algorithm.  The resulting spectral types can be found in Table \ref{binaries}.

We also performed a consistency check  to determine whether the absolute magnitude of each substellar object was consistent with our determined spectral type and the assumed $Gaia$ distance. We compared the measured AllWISE $W1$ magnitude for each of the substellar companions to the absolute magnitude-spectral type relations in \citet{dupuy} for field L and T dwarfs. 

All measured $W1$ absolute magnitudes are consistent with the \citet{dupuy} absolute magnitudes within the errors apart from WDJ082545.09-021024.73B which has a predicted magnitude $\sim$0.7 magnitudes brighter than the measured $W1$ magnitude.  This is not surprising, as subdwarfs often have different colours when compared to field dwarfs despite the broad similarities in their spectra. Figure 17 from \citet{Zhang18} suggests WDJ082545.09-021024.73B should have a spectral type of around sdL2, with the i-$J$ colour relations suggesting sdL1 as a spectral type - consistent with our results.  These relations give a distance range of 76-100~pc for the subdwarf which is broadly consistent with the $Gaia$ distance.

\subsection{Kinematics}
In order to determine if the white and brown dwarfs were genuinely associated, as opposed to being a chance alignment on the sky, we used \textsc{CoMover} \citep{comover} inputting the mass of the white dwarf and kinematics from Table \ref{table:pm}. \textsc{CoMover} compares the kinematics of the two binary components to each other, and a field-star model to determine the likelihood the binary is associated.

For all systems we assumed the substellar companion was at the distance of the white dwarf except for 2MASS J01360922-2556079 which has a distance measured from $Gaia$. We also assumed no radial velocity of the white dwarf as we were unable to measure this reliably from our spectra for all targets.  

The results  in Table \ref{comover} show all systems are highly likely to be truely associated with probabilities of association all above 99 per cent.

\begin{table}
    \centering
    \caption{\textsc{CoMover} analysis of the new systems. The analysis shows all systems are likely to be true binaries.} \label{comover}
    \begin{tabular}{l c c c}
     \hline
     Name & P$_{\rm co-moving}$&P$_{\rm field}$&Separation\\
    &per cent&per cent&au\\
     \hline
WDJ000837.22+351144.52&99.97&0.02&18505\\
GALEX J003930.0-491609&99.5&0.5&28570\\
WDJ013608.94-255614.10 &99.99&0.01&281823\\
WDJ015501.26-130749.19&99.95&0.05&23833\\
 WDJ035906.38+135938.36 &100&0&280\\
WDJ050653.57-644820.7 &99.99&0.001&1449\\
WDJ082545.09-021024.73&99.99&0.001&7433\\
LSPM J1447+5427&100&0&3460\\
WDJ185520.08-231440.90&99.99&0.01&3552\\
WDJ201324.22+022530.42&100&0&2220\\
 
\hline
     \end{tabular}
       \end{table}

\section{Discussion}

We have confirmed 10 new systems comprising a white dwarf and substellar companion, adding 8 new systems containing an L dwarf, one containing a T dwarf and one containing a subdwarf to the previously known sample of 11 systems, 5 of which were L dwarfs and two are subdwarfs. We have collated the literature parameters for these previously known systems and updated distances and separations where appropriate using $Gaia$ DR3 kinematics (Table \ref{binaries}).  Of the new systems, 7 are within 100~pc, taking the total known systems to 19 within that volume. The population synthesis work of \citet{santos} predicted 13$\pm$5 systems, around 0.1 per cent of the known white dwarfs, and the majority of these systems are expected to be wide, with only 3 of the systems within 100~pc post-common envelope binaries. The new systems are broadly consistent with the population modelled by \citet{santos} with effective temperatures of less than 10,000~K and masses between 0.5-0.75~M$_{\odot}$. 

Despite adding 7 systems to the previously known 4 containing an early L dwarf, four of these systems (SDSS J000837.26+351144.2AB, GALEX J003930.0-491609AB, 2MASS J01550139-130749AB and WDJ035906.38+135938.36AB) have featureless DC white dwarf primaries, meaning we cannot directly measure the log g of the white dwarf, and so we have made assumptions that the atmosphere is hydrogen rich. And two of these systems, GALEX J003930.0-491609AB and WDJ035906.38+135938.36AB lack spectroscopic confirmation for the substellar companion, although we would expect $SPHEREx$ or $Euclid$ to obtain observations of these in their operational lifetimes (e.g. \citealt{euclid, gagne}). Of the remaining systems: WD01360922-2556079AB and WDJ18552007-2314461AB contain DA white dwarfs, however we are unable to determine a total age for these systems as their masses and temperatures mean they are not represented on the IFMR. Interestingly, three of the white dwarfs in these new systems have a  low enough mass (e.g. $<$0.48 ~M$_{\odot}$ that could suggest a phase of common envelope has occurred (e.g. \citealt{marsh, zorotovic, brown22, parsons26}
). None of the white dwarfs show any unusual signs of having additional unresolved companions, although LSPM J1447+5427 has a $Gaia$ RUWE of 1.436 which could suggest an additional unresolved companion to the white dwarf which may be revealed in $Gaia$ DR4.

Sadly, the lack of accurate age determinations means while we have doubled the number of systems known, only the one system hosting a T dwarf, WDJ050653.57-644820.7AB has an age estimate and would be suitable as a benchmark system.   Future searches for companions to the $Gaia$ DR3 white dwarfs using $SPHEREx$ or $Euclid$ which provide deeper photometry than UKIDSS and VHS and low resolution spectra may allow more early L dwarfs with DA companions to be discovered.

All of our systems are widely separated. WDJ035906.38+135938.36  has the smallest projected separation at 280 au, followed by WDJ050653.57-644820.7 at 1449 au and WDJ201324.22+022530.42 at 3552 au. All the remaining systems are widely separated with WDJ000837.22+351144.52AB (18505 au), WDJ015501.26-130749.19AB  (23833 au) and GALEX J003930.0-491609 99.5 0.5 (28570 au) having separations similar to that of LSPM1459+0857AB (27093 au), the widest previously known binary. 

The separation of WDJ013608.94-255614.10AB  is 281823 au, and so while the componets passed all tests for a co-moving pair, it is unclear how bound these pairs may be. All these extremely wide systems may be akin to a "cluster of two"  and a co-moving pair as opposed to a closer bound binary system such as GD165AB or PHL5038AB.

\begin{table*}
    \centering
    \caption{Table of known wide systems comprising a white dwarf and a companion with L spectral type or later. Where known the white dwarf spectral classification is given as well as the effective temperature. Total ages and separations using the $Gaia$ DR3 distances have been updated for the systems with this work as a reference. } 
    \label{binaries}
    \begin{tabular}{l c c c c l }
       \\ \hline \\
         Name&WD T$_{\rm eff}$&BD spt&age&sep&refs\\ 
            &K&&Gyr&au\\
         \hline 
        PHL5038AB&7525$\pm$25 (DA)&L8-9&10.26$^{+3.09}_{-3.61}$& 66$^{+12}_{-24}$&\citet{casewell24}\\%casewell24\\
         GD165AB&12392$\pm$195 (DA)&L4&2.32$_{-0.70}^{+2.56}$&126$\pm$0.1& \citet{bedard17},\\
         &&&&&\citet{gonzales22},\\
         &&&&&this work\\
         SDSS J222551.65+001637.7AB&10926$\pm$246 (DA)&L4&1.97$^{+4.41}_{-0.76}$&207$^{+13}_{-12}$&\citet{french23}\\%french
         WDJ080648.05+221551.65AB&5702$\pm$24 (DA)&L3&5.56$^{+3.08}_{-0.98}$&385$\pm$2.5&\citet{kilic25},\\
&&&&&\citet{bravo}, this work\\
LSPM J0055+5948AB&4734$\pm$81 (DC)&T8&10$\pm$3&402$\pm$3&\citet{meisner}\\
          COCONUTS-1B&5115$\pm$61 (DA)&T4&7.3$^{+2.8}_{-1.6}$&1280&\citet{coconuts}]\\%cocnuts paper only
 VVV J12564163-6202039AB&4440$\pm$250 (DC)&sdL3&10.5$^{+3.3}_{-2.1}$&1375$^{+35}_{-33}$&\citet{zhang24}\\%Zhang\\
 LSPM J0241+2553&6620$\pm$157 (DA)&L1&4.4$^{+3.5}_{-1.0}$&2380$\pm$35&\citet{vincent24},\\
 &&&&&\citet{deacon14}, \\
 &&&&&this work\\
  WD 0806-661AB&10205$\pm$390(DQ)&Y1&2$\pm$0.5&2504$\pm$1&\citet{giammichele}\\
  &&&&&\citet{leggett15}\\
  &&&&&\citet{luhman_0806}, this work\\
   WOLF 1130BC&$\leq$7000 & sdT8&$>$3.4&3126$\pm$2& \citet{mace13, mace18}\\
  LSPM1459+0857AB&5436$\pm$35 (DA)&T4.5&$>$4.8&27093$\pm$553& \citet{dayjones}\\
  &&&&& \citet{kilic25}, this work\\

 \hline

         \end{tabular}
         \end{table*}

\section{Conclusions}

We have presented the discovery of 10 new systems comprising white dwarfs with ultracool dwarf companions, all of which have spectral types L or T discovered as part of the Backyard worlds citizen science project. These binaries have doubled the sample of known, wide white dwarf-substellar binaries, although uncertain age determinations for the white dwarf and featureless DC spectral types mean only one system, WDJ050653.57-644820.7, the only one hosting a T dwarf is useful as a potential benchmark system. This takes the total number of benchmark systems up to 8, with separations ranging from $\sim$70~AU up to 27,000~K. It would be interesting to see whether future population synthesis work can replicate the range of separations seen in the detected population.

We suggest due to the extreme orbital separation for many of these systems that they may be better described as co-moving pairs than binaries, as the separations are often thousands of au.

New facilities such as $Euclid$ and $SPHEREx$ will help identify new cool companions to the known $Gaia$ white dwarf population which can be used as part of population synethsis modelling to understand the formation and evolution of these binaries.

\section*{Acknowledgements}
SLC was supported by an STFC Ernest Rutherford Fellowship ST/R003726/1 for the majority of this work. Beth Henderson was supported by an STFC studentship and Jenni R. French was supported by a University of Leicester College of Science and Engineering PhD studentship. JRF is supported by the ERC/UKRI Frontier Research Guarantee programme (EP/Z000327/1/CandY)

For the purpose of open access, the author has applied a Creative Commons Attribution (CC BY) licence to the Author Accepted Manuscript version arising from this submission.

This work is based on observations obtained at the international Gemini Observatory, a program of NSF NOIRLab , which is managed by the Association of Universities for Research in Astronomy (AURA) under a cooperative agreement with the U.S. National Science Foundation on behalf of the Gemini Observatory partnership: the U.S. National Science Foundation (United States), National Research Council (Canada), Agencia Nacional de Investigación y Desarrollo (Chile), Ministerio de Ciencia, Tecnología e Innovación (Argentina), Ministério da Ciência, Tecnologia, Inovações e Comunicações (Brazil), and Korea Astronomy and Space Science Institute (Republic of Korea).  The near-IR data were taken as a visiting Astronomer at the Infrared Telescope Facility, which is operated by the University of Hawaii under contract 80HQTR24DA010 with the National Aeronautics and Space Administration.

This paper includes data gathered with the 6.5 meter Magellan Telescopes located at Las Campanas Observatory, Chile. 

This work was enabled by observations made from the Gemini North telescope, Keck and IRTF, all located within the Maunakea Science Reserve and adjacent to the summit of Maunakea. We are grateful for the privilege of observing the Universe from a place that is unique in both its astronomical quality and its cultural significance.

This publication uses data generated via the Zooniverse.org platform, development of which is funded by generous support, including a Global Impact Award from Google, and by a grant from the Alfred P. Sloan Foundation.

%%%%%%%%%%%%%%%%%%%%%%%%%%%%%%%%%%%%%%%%%%%%%%%%%%
\section*{Data Availability}

IRTF, Gemini, Magellan and Keck data are available in public archives. The Gemini data in this paper were (and may be) acquired through the Gemini Observatory Archive at NSF NOIRLab and processed using DRAGONS (Data Reduction for Astronomy from Gemini Observatory North and South). THe IRTF data are available at the IRTF archive, and the reduction pipeline SpeXtool is freely available. 
All photometry used is in public archives. The \textsc{CoMover} software is publically available.



\bibliographystyle{mnras}
\bibliography{refs} % if your bibtex file is called example.bib

%\begin{thebibliography}{99}
%\end{thebibliography}

%%%%%%%%%%%%%%%%%%%%%%%%%%%%%%%%%%%%%%%%%%%%%%%%%%

%%%%%%%%%%%%%%%%% APPENDICES %%%%%%%%%%%%%%%%%%%%%

%\appendix



%%%%%%%%%%%%%%%%%%%%%%%%%%%%%%%%%%%%%%%%%%%%%%%%%%

% Don't change these lines
\bsp	% typesetting comment
\label{lastpage}
\end{document}